\documentclass[11pt,letterpaper]{article}
\usepackage[margin=0.62in,top=0.55in,bottom=0.55in]{geometry}
\usepackage{amsmath,amssymb,multicol,tikz}
\usepackage[hidelinks]{hyperref}
\hypersetup{pdftitle={Invariant Subspaces and Phase Rigidity in a Superatom Ring},pdfauthor={Itai Panas}}
\newcommand{\ket}[1]{\lvert #1\rangle}
\newcommand{\lead}[1]{\noindent\textit{#1.}\enspace}
\newcommand{\ring}[1]{%
\foreach \j in {0,...,7}{\coordinate (p\j) at ({90-45*\j}:0.63);}
\ifnum#1=2\else
\foreach \j/\k in {0/1,2/3,4/5,6/7}{\draw[line width=1.6pt] (p\j)--(p\k);}
\fi
\ifnum#1>0
\foreach \j/\k in {1/2,3/4,5/6,7/0}{\draw[line width=0.68pt] (p\j)--(p\k);}
\fi
\foreach \j in {0,...,7}{\fill (p\j) circle (1.7pt);}}
\newcommand{\dopingfigure}{%
\begingroup
\definecolor{af}{HTML}{705189}\definecolor{spin}{HTML}{3B6593}%
\definecolor{charge}{HTML}{A76023}\definecolor{sc}{HTML}{087A70}%
\definecolor{ink}{HTML}{18323E}
\begin{tikzpicture}[x=54cm,y=3.0cm,font=\small,
  axis/.style={draw=black!57,line width=.45pt},
  gap/.style={line width=1.05pt},extrap/.style={dash pattern=on 4pt off 2.5pt}]
  \def\afcurve{plot[domain=0:1,samples=60,variable=\z]
    ({.052*\z},{1.46*(1-\z^1.85)})}
  \def\sccurve{plot[domain=0:1,samples=100,variable=\z]
    ({.065+.202*\z},{8*\z*(1-\z)/(5*\z+1.6*(1-\z))})}
  \coordinate (critical) at (.194,0);
  \coordinate (optimum) at (.137983,.652696);
  \coordinate (spinCross) at (.104727,.557118);
  \coordinate (cdwCross) at (.130561,.648701);
  \fill[af!13] \afcurve -- (0,0) -- cycle;
  \fill[sc!12] \sccurve -- cycle;
  \draw[af,line width=1.25pt] \afcurve;
  \draw[sc,line width=1.25pt] \sccurve;
  \draw[axis] (0,1.56) -- (0,0) -- (.274,0);
  \draw[sc!70,densely dotted] (.137983,0) -- (optimum);
  \fill[sc] (optimum) circle[radius=1.65pt];
  \draw[spin,gap] (.061,.83) -- (spinCross);
  \draw[spin,gap,extrap] (spinCross) -- (critical);
  \draw[charge,gap] (.061,1.36) -- (cdwCross);
  \draw[charge,gap,extrap] (cdwCross) -- (critical);
  \filldraw[fill=ink,draw=white,line width=.5pt] (critical) circle[radius=2.8pt];
  \node[af] at (.018,.40) {Static AF};
  \node[af] at (.032,1.18) {$T_N$};
  \node[sc] at (.070,.30) {$T_c$};
  \node[sc] at (.213,.12) {$D_s>0$};
  \node[spin,anchor=west] at (.063,.86) {$T_\sigma^*$ spin gap};
  \node[charge,anchor=west] at (.113,.99) {$T_\pi^*$ CDW gap};
  \draw[ink,gap] (.180,1.36)--(.195,1.36);
  \node[anchor=west] at (.196,1.36) {Gap onset above $T_c$};
  \draw[ink,gap,extrap] (.180,1.15)--(.195,1.15);
  \node[anchor=west] at (.196,1.15) {Extrapolation below $T_c$};
  \node[anchor=north east] at (0,0) {$0$};
  \node[below] at (.052,0) {$p_{\rm AF}$};
  \node[below] at (.137983,0) {$p_{\rm opt}$};
  \node[below] at (critical) {$p^*$};
  \node[rotate=90] at (-.007,.79) {Temperature, $T$};
  \node at (.137,-.28) {Hole doping, $p$};
\end{tikzpicture}\endgroup}

\begin{document}
\lefthyphenmin=3\relax\righthyphenmin=3\relax
\begin{center}
{\Large\bfseries Invariant Subspaces and Phase Rigidity in a Superatom Ring\par}
\vspace{7pt}
{\normalsize Itai Panas\par}
\vspace{2pt}
{\footnotesize Department of Chemistry and Chemical Engineering, Chalmers University of Technology, SE-412 96 Gothenburg, Sweden\par}
\end{center}
\begin{center}\begin{minipage}{0.90\textwidth}\small
We revisit the superatom picture of cuprate superconductivity by asking when a shared Cooper-pair resonance can leave a given two-superatom partnership and what that freedom implies for collective phase rigidity. In the 1999 cuprate model virtual spin excitations establish coherence among hole-cluster resonances. We propose that $c$-axis phonons modulate hole confinement, allowing charge to move as clusters dissolve and re-form. At fixed transfer sum $t_1+t_2$, connecting dimers gives finite phase stiffness at unchanged zero-flux energy per pair. Adding an intact dimer to the 2012 ring releases $2|\beta|$ per added pair. Bulk phase stiffness defines the dome, within which coherence may sustain the spin and charge gaps beyond their proposed common normal-state endpoint.
\end{minipage}\end{center}
\vspace{1pt}
\begin{multicols}{2}
\raggedcolumns
\fontsize{10pt}{11.5pt}\selectfont
\setlength{\abovedisplayskip}{5pt}
\setlength{\belowdisplayskip}{5pt}
\setlength{\abovedisplayshortskip}{3pt}
\setlength{\belowdisplayshortskip}{4pt}
Claude (Anthropic) constructed a bounded operator $T$ on complex $\ell^2$ whose only closed invariant subspaces are $\{0\}$ and $\ell^2$ \cite{claude,badea}. The 1999 model derived a superconducting gap from coherent hole-cluster resonances \cite{panas99} and linked their off-diagonal long-range order to virtual spin excitations \cite{panas99aip}. In the 2012 model a composite Cooper pair spans two superatoms \cite{panas12}. We test the same subspaces for $T$ and an infinite chain. A finite ring illustrates phase rigidity. Threading magnetic flux through the ring imposes a phase twist on the pair amplitude. The energy cost of a small twist measures the collective phase stiffness.

\lead{Mobile hole clusters}
The 1999 study quantified signatures of local pair breaking in a weakly dispersing oxygen band and related them to the YBa$_2$Cu$_3$O$_{6+x}$ spin-flip response through nonadiabatic coupling to an antiferromagnetic band \cite{panas99}. In Bi2201 models a weaker crystal field brings an O $2p_\pi$ band through the Fermi level, offering an explanation for particle--hole asymmetry across the pseudogap \cite{pseudogap11}. In HgBa$_2$CuO$_{4+\delta}$, interstitial oxygen favors outward Ba$^{2+}$ displacement, which raises O $2p_\pi$ states toward the Fermi level \cite{panas15}. We propose that $c$-axis lattice motion, such as the Ba mode near 165~cm$^{-1}$ \cite{auvray}, modulates the local crystal field. When confinement weakens, a superatom (a hole cluster) can dissolve. The released holes carry charge through the CuO$_2$ plane and can form clusters elsewhere.

A patch exchanging holes with the plane admits a grand-canonical description if it equilibrates at temperature $T$ and hole chemical potential $\mu_h$. At zero temperature Ref.~\cite{panas15} instead partitions the system into an oxygen $\pi$ charge-density-wave channel and a Cu--O $\sigma$ antiferromagnetic channel at a common chemical potential. In Eq.~(4) of that work, pair breaking in the charge channel accompanies a complementary spin transition in the magnetic channel. A transition forbidden to either isolated channel by a selection rule can thus enter the joint state while preserving its total quantum numbers. The transfer in Eq.~(8) of Ref.~\cite{panas15} changes the particle count of each channel within an invariant total-charge sector.

\lead{Local two-hole states and the shared resonance}
The 2012 model retains the 1999 nonadiabatic spin coupling \cite{panas99,panas12}. Two holes on superatom $i$ can occupy the pair state $\ket{P_i}$ or the pair-broken state $\ket{PB_i}$. Both have the same hole count. Their different local energies make an isolated superposition nonstationary. In the entangled ground state the two configurations enter with amplitudes $v_i$ and $u_i$, conditional on complementary states of another superatom and the AF $\sigma$ band. Virtual magnon exchange supplies the compensating spin and couples $P_iPB_j$ to $PB_iP_j$ in a coherent superposition. Among the superatoms present at any instant, several partners can contribute. For real amplitudes the coupling has magnitude [Eq.~(5) of Ref.~\cite{panas12}]
\begin{equation}
 |\beta_{ij}|=|u_i v_i u_j v_j|J_{\rm local},
 \label{coupling}
\end{equation}
where $J_{\rm local}$ is the exchange energy. The shared resonance forms a composite Cooper pair when $J_{\rm local}$ matches the local $P_i\to PB_i$ excitation energy $\delta_{\rm local}$. We expect $\delta_{\rm local}$ to be of order the characteristic superconducting gap. The $PB_i$ component participates in the intact pair. Dissociation of the shared resonance yields two unbound holes. A bound resonance present above $T_c$ is preformed.

The $\alpha$-FeSe study explored the proposed universality of this mechanism (Eq.~(3) and Fig.~5 of Ref.~\cite{fese10}). The superatom analogue is one Fe$^{2+}$ center with nearly degenerate $S=0$ configurations. Its $3d_{3z^2-r^2}$ and $3d_{xy}$ orbitals form the charge channel. Its $3d_{xz}$ and $3d_{yz}$ orbitals form the magnetic order-parameter channel, which transmits phase between centers through the antiferromagnetic $S=1$ Fe sublattice. Pairing in one channel accompanies virtual pair breaking in the other. A real-space Cooper pair spans at least two centers.

The correlated ground state contains virtual amplitudes for excitations across the spin and charge gaps. Thermal quasiparticles can populate states across either gap \cite{panas15}. For a pure entangled state of the two channels, tracing out either partner gives a positive reduced von Neumann entropy, while the joint state has zero entropy. At finite temperature the reduced entropies also include thermal mixing. The entropy in $F=U-TS$ belongs to the full equilibrium state. If condensation reduces this entropy, the decrease in internal energy must exceed $T$ times the entropy loss.

For two equivalent superatoms with local energy $\alpha$, the resonance Hamiltonian is
\begin{equation}
 H_{\rm d}=\begin{pmatrix}\alpha&-b\\-b&\alpha\end{pmatrix},\qquad b=|\beta_{12}|>0.
\end{equation}
The symmetric and antisymmetric eigenstates have an energy splitting of $2b$. For site amplitudes of equal magnitude and relative phase $\varphi$, the energy is $\alpha-b\cos\varphi$. The two site probabilities stay at $1/2$ while the phase selects the resonance energy. Detuning the two site energies by $\Delta$ reduces mixing according to $|\tan 2\theta|=2b/|\Delta|$. A splitting measures a resonance energy. An electrical current requires charge displacement.

\lead{Confinement to one dimer}
In any geometry, a \emph{transfer link} coherently redistributes the amplitude of an intact Cooper-pair resonance between superatoms, conserving the total number $N_b$ of bound pairs. Its site-basis criterion is $\langle i|H|j\rangle\ne0$ ($i\ne j$). In Fig.~\ref{fig:dimers}, $\ket{j}$ labels site $j$'s contribution to the charge-$2e$ resonance. The site energy is $\epsilon_p$. Effective amplitudes $t_1$ within dimers and $t_2$ between them follow the geometry of Eqs.~(11) and (14) of Ref.~\cite{panas12}.

A dimer specifies two superatoms sharing the resonance. Let $P_{\rm d}$ project onto their site states. The dimer subspace is invariant under $H$ precisely when
\begin{equation}
 (1-P_{\rm d})HP_{\rm d}=0.
 \label{invariance}
\end{equation}
With $t_2=0$ the original dimers confine the pair. With $t_1=0$ the shifted dimers do (Fig.~\ref{fig:dimers}). On the connected ring every nonempty proper subset of sites has a transfer link to its exterior, so its site states span a noninvariant subspace. The test concerns the span of the chosen sites. Individual eigenstates may have nodes. The uniform zero-flux ground state describes how the shared resonance is distributed among hosts. Its internal symmetry is a separate question. The 1999 study proposed a local angular $d$-wave instability \cite{panas99}. A $d_{x^2-y^2}$ pair amplitude changes sign under a $90^\circ$ in-plane rotation \cite{tsuei94}.

\begin{center}
\begin{minipage}{0.98\columnwidth}
\centering
\begin{tikzpicture}
\begin{scope}[xshift=-2.56cm]\ring{0}\node[font=\footnotesize] at (0,-1.03) {Original dimers};\end{scope}
\begin{scope}\ring{2}\node[font=\footnotesize] at (0,-1.03) {Shifted dimers};\end{scope}
\begin{scope}[xshift=2.56cm]\ring{1}\node[font=\footnotesize] at (0,-1.03) {Connected ring};\end{scope}
\end{tikzpicture}
\par\smallskip\raggedright\footnotesize
\refstepcounter{figure}\label{fig:dimers}FIG. \thefigure. Each panel shows the allowed transfers at zero flux for eight superatoms accommodating four Cooper pairs. Heavy and thin lines denote transfer links with amplitudes $t_1$ and $t_2$, respectively. Either set alone gives isolated dimers. Together they give a closed path.
\end{minipage}
\end{center}

For $L=2M$ sites we fix $N_b=M$, the maximum pair count in Eq.~(16) of Ref.~\cite{panas12}. We treat the bound pairs as ideal bosons, neglecting exclusion between overlapping configurations. On fixed hosts, magnon exchange couples $P_iPB_j$ to $PB_iP_j$ with two holes on each host in both configurations. We assume that, as clusters dissolve and re-form, holes move between hosts while the resonance retains its phase and carries charge $2e$. The constituent holes can change. Under this assumption, flux $\mathcal F$ imposes a twist $\Phi=2e\mathcal F/\hbar$ per circuit. We use unit site spacing. The off-diagonal Bloch element is $-(t_1+t_2e^{-ik})$ with cell momenta $k=(2\pi m+\Phi)/M$. For $t_1,t_2\geq 0$ the lower band has energy
\begin{equation}
 \varepsilon_-(k)=\epsilon_p-\sqrt{t_1^2+t_2^2+2t_1t_2\cos k}.
 \label{pairband}
\end{equation}

\lead{Dimer and momentum subspaces}
The $L$-site ring has one-pair space $\mathbb C^L$. Repeating its two-site cell indefinitely gives the separable, infinite-dimensional space $\mathcal H=\ell^2(\mathbb Z;\mathbb C^2)$. The pair Hamiltonian is bounded, with $\|H_\infty\|\leq|\epsilon_p|+t_1+t_2$. Choose a unitary $U:\ell^2\to\mathcal H$ and set $T_U=UTU^\dagger$ for the counterexample operator $T$. Let $P_{\rm d}$ project onto one cell and $P_I$ onto wave packets with cell momenta in $I=(0,\pi)$. Both ranges are closed, nonzero, and proper. Each entry $\|(1-P)AP\|$ vanishes precisely when the range is invariant.
\[
 \begin{array}{c|cc}
   A & P_{\rm d} & P_I\\ \hline
   T_U       & >0  & >0\\
   H_\infty  & t_2 & 0
 \end{array}
\]
Theorem~1.1 of Ref.~\cite{claude} gives the first row for any $U$ because every nonzero proper closed subspace fails the invariance test for $T_U$. In the second row, $t_2>0$ couples each cell site to an exterior site. A pair can leave this partnership. Take $t_1=0$ with $t_2>0$. Each shifted dimer in Fig.~\ref{fig:dimers} still confines its component of the resonance. No transfer path winds around the ring, and its stiffness $D$ vanishes [Eq.~(\ref{stiff})]. The self-adjoint $H_\infty$ has nontrivial invariant spectral subspaces. Cell translation symmetry also preserves momentum support, independently of condensation. Fluctuating hosts can break this symmetry and mix pair momenta.

Take $t_1=t_2=t>0$ and a nonzero trial state $\psi$ supported on $\pi/2\leq k\leq\pi$. Its $H_\infty$ iterates retain this support, so their normalized superpositions have energy at least $\epsilon_p-\sqrt{2}\,t$ by Eq.~(\ref{pairband}). The $T_U$ iterates of the same $\psi$ span a dense subspace. The variational minima of the bounded $H_\infty$ over their successive finite spans therefore converge from above to the full band minimum $\epsilon_p-2t$.

\lead{Resonance stabilization on joining the ring}
Let $E_R(n)$ be the zero-flux energy of $n$ pairs on $2n$ superatoms. Incorporating an intact dimer of energy $E_{\rm d}$ enlarges the ring to $2(n+1)$ superatoms with $n+1$ pairs. The energy released is
\[
 G_{\rm emb}(n)=E_R(n)+E_{\rm d}-E_R(n+1).
\]
For $N=2n$ superatoms, the 2012 dimer and ring energies are $N(\alpha+\beta)$ and $N(\alpha+2\beta)$ [Eqs.~(12b) and (15d) of Ref.~\cite{panas12}]. Equivalent sites share equal resonance amplitudes with fixed relative phase [Eq.~(15c)]. For $\beta<0$ the ring gains $2n|\beta|$ at fixed coupling. Thus each intact dimer releases $G_{\rm emb}=2|\beta|$ on joining, independent of $n$. This gain for an already bound pair is $\mu_{\rm BEC}=2u^2v^2J_{\rm local}$, or $\delta_{\rm local}/2$ at resonance for $u^2=v^2=1/2$ [Eqs.~(24) and (29)].

In the effective band, fixing $t_1=t$ and raising $t_2$ from zero to $t$ releases $t$ per pair. Matching the embedding gain gives $t=2|\beta|$. Matching the isolated-dimer splitting in Eq.~(2) would give $2t=2|\beta|$. A single $t$ cannot reproduce both energies for $\beta\ne0$. Equation~(5) uses $t_1,t_2$ directly. A bulk condensation energy requires normal and superconducting free energies at equal temperature and doping.

\lead{Phase stiffness within the bound-pair manifold}
A microscopic test requires a charge-transfer process during cluster re-formation and its coupling to flux. The dissociation threshold for two unbound holes must be calculated separately to compare it with the superconducting gap.

For $N_b=M$ ideal bound pairs at zero temperature and small twist $\Phi$, the total ring ground-state energy is $E_0(\Phi)=N_b\varepsilon_-(\Phi/M)$. Here $\varepsilon_-(k)$ is the one-pair energy at cell momentum $k$. Writing $E_0(\Phi)-E_0(0)=D\Phi^2/(2L)+O(\Phi^4)$ \cite{fisher} gives
\begin{equation}
 D=L\left.\frac{d^2 E_0}{d\Phi^2}\right|_{\Phi=0}
 =2\left.\frac{d^2\varepsilon_-}{dk^2}\right|_{k=0}
 =\frac{2t_1t_2}{t_1+t_2}
 \label{stiff}
\end{equation}
for $t_1+t_2>0$. The chain rule gives the factor $LN_b/M^2=2$. For isolated dimers, rephasing one site per dimer removes the twist. With both transfers positive, a twist around the ring costs energy. Equation~(5) measures the flux response of the finite ring. Establishing bulk superconducting rigidity requires the equilibrium transverse current response in the long-wavelength limit \cite{scalapino93}.

\lead{Bound pairs and collective phase stiffness}
Hold the ring size, site energy $\epsilon_p$, and transfer sum $s=t_1+t_2>0$ fixed. At zero twist the uniform one-pair state spans an invariant subspace for every transfer imbalance $x=(t_1-t_2)/s$. For ideal bound pairs, Eqs.~(4) and~(5) give
\begin{equation}
 \frac{E_0(0)}{N_b}=\epsilon_p-s,\qquad D=\tfrac{s}{2}(1-x^2).
 \label{fixedenergy}
\end{equation}
With $t_1=s$ and $t_2=0$, each isolated dimer can sustain a shared pair resonance. The relative phases of different dimers are free, so $D=0$. With $t_1=t_2=s/2$, the resonance can transfer around the ring. A twist now costs energy, giving $D=s/2$ at the same zero-twist energy per pair.

\lead{Bulk phase stiffness and the two gap onsets}
Positive equilibrium bulk phase stiffness $D_s(p,T)$ defines the dome of the proposed composite-pair condensate \cite{panas12}. At fixed $p$, its onset on cooling gives $T_c(p)$. Equation~(\ref{fixedenergy}) illustrates stiffness on a ring at zero temperature. Guided by Eq.~(\ref{stiff}), Fig.~\ref{fig:doping} sketches $k_{\rm B}T_c(p)\propto AB/(A+B)$ for a rising phase-ordering scale $A(p)$ and a falling pairing scale $B(p)$. Predicting $T_c(p)$ requires the finite-temperature bulk stiffness.

The 1999 model linked the spin and charge gaps to superexchange and hole clustering, respectively \cite{panas99aip}. We propose that $c$-axis buffer-cation phonons drive holes from Cu--O--Cu $\sigma$ to in-plane O $2p_\pi$ states on cooling at fixed doping \cite{pseudogap11,panas15}. Hole accumulation favors a charge-density-wave (CDW) gap in $\pi$. Depletion of $\sigma$ can restore local AF superexchange beyond the endpoint $p_{\rm AF}$ of static N\'eel order. If this recovery suppresses low-energy spin excitations at the CDW onset, both gaps open together. If that coincidence persists with doping up to the endpoint, a single onset curve is extrapolated to $T=0$ beneath the dome. If more transfer is needed, the spin gap follows the CDW gap on cooling. For these distinct onsets, Fig.~\ref{fig:doping} proposes a common quantum critical point, $T_\sigma^*(p^*)=T_\pi^*(p^*)=0$. Where both gaps open above $T_c$, coupled spin and cluster excitations may bind pairs without bulk rigidity. For $p>p^*$ cooperation may sustain both gaps below $T_c$. Pair survival above $T_c$ there remains open.

\lead{Implication for the cuprates}
Magnon exchange on existing superatoms transfers pair-resonance amplitude while each host retains two holes. In the proposed mechanism, holes carry charge through the plane as clusters dissolve and re-form. The flux response in Eq.~(\ref{stiff}) assumes that the shared resonance retains its phase through this redistribution. Normal-state diffusion alone does not determine the coherent transfer amplitudes. Josephson coupling between adjacent CuO$_2$ planes allows their individual pair numbers to fluctuate while conserving their sum, and the energy cost of a relative phase twist defines the interplane stiffness \cite{panas12,laplace16}.

\end{multicols}
\begin{center}
\begin{minipage}{0.97\textwidth}\centering
\dopingfigure
\par\smallskip\raggedright\footnotesize
\refstepcounter{figure}\label{fig:doping}%
FIG. \thefigure. Green marks $D_s(p,T)>0$ below $T_c(p)$. The distinct normal-state spin-gap (blue) and CDW-gap (orange) onsets are drawn with the CDW gap opening first. Dashed lines show their proposed convergence at $(p^*,0)$. Figure~1 of Ref.~\cite{fese10} placed the spin onset higher. For $p>p^*$ cooperation may sustain both gaps below $T_c$. Static AF order ends at $p_{\rm AF}$.
\end{minipage}
\end{center}
\begin{multicols}{2}
\raggedcolumns\fontsize{10pt}{11.5pt}\selectfont

\lead{Experimental consequence}
For $p>p^*$, suppressing coherence at fixed doping should weaken both condensate-induced gap features. Driving the $c$-axis Ba mode in HgBa$_2$CuO$_{4+\delta}$ while measuring in-plane conductivity would probe lattice-assisted hole motion. Direct transfer by this mode requires a nonzero $\sigma$--$\pi$ electron--phonon matrix element. If arresting hole redistribution interrupts coherent charge transfer around the ring, the in-plane stiffness from this channel vanishes. Local spin-flip excitations and a shared resonance on an existing dimer may persist.

\lead{Comparison with Anderson's resonating valence bonds}
Both pictures allow alternative partners. In Anderson's proposal the Mott insulator resonates among spin-singlet coverings. Sufficient doping supplies the mobile charge for these correlations to support a superconducting condensate \cite{anderson87}. In the superatom picture, virtual magnons in the antiferromagnetic background mediate phase coherence between complementary paired and pair-broken amplitudes on different superatoms. The resulting bound charge-$2e$ resonance spans two hole clusters \cite{panas12}. The holes and plaquettes contributing to a given resonance can change. We propose that these preformed pairs Bose condense into a common phase-coherent state across the CuO$_2$ plane.

\par\smallskip\noindent{\footnotesize\textit{Acknowledgment.} The author used OpenAI's ChatGPT to help develop and check the ring calculation, prepare the figures, and draft and revise the manuscript.\par}

\end{multicols}


\clearpage
\begin{thebibliography}{14}\small\setlength{\itemsep}{3pt}\setlength{\parsep}{0pt}
\bibitem{claude} Claude (Anthropic), \href{https://hexagonmath.org/2612.00240v1}{A counterexample to the invariant subspace problem on $\ell^2$}, Hexagon 2612.00240v1 (2026).
\bibitem{badea} C. Badea, \href{https://hexagonmath.org/2612.00458v1}{A Hilbert space operator without non-trivial closed invariant subspaces: The coupled-block construction explained}, Hexagon 2612.00458v1 (2026).
\bibitem{panas99} I. Panas, \href{https://doi.org/10.1021/jp990490l}{Quantum chemical formulation of high-$T_c$ superconductivity}, J. Phys. Chem. B \textbf{103}, 10767 (1999).
\bibitem{panas99aip} I. Panas, \href{https://doi.org/10.1063/1.59584}{Microscopic theory for high-$T_c$ superconductivity}, AIP Conf. Proc. \textbf{483}, 85--89 (1999).
\bibitem{panas12} I. Panas, \href{https://doi.org/10.1016/j.physc.2012.04.011}{Superatom representation of high-$T_{\rm C}$ superconductivity}, Physica C \textbf{480}, 137--143 (2012).
\bibitem{pseudogap11} I. Panas, \href{https://doi.org/10.1103/PhysRevB.83.024508}{Particle-hole symmetry breaking in the pseudogap state of Pb$_{0.55}$Bi$_{1.5}$Sr$_{1.6}$La$_{0.4}$CuO$_{6+\delta}$: A quantum chemical perspective}, Phys. Rev. B \textbf{83}, 024508 (2011).
\bibitem{panas15} I. Panas, \href{https://doi.org/10.3390/e17106765}{A tale of two entangled instabilities---the dual role of $\delta$-O in HgBa$_2$Ca$_{n-1}$Cu$_n$O$_{2(n+1)+\delta}$}, Entropy \textbf{17}, 6765 (2015).
\bibitem{auvray} N. Auvray \textit{et al.}, \href{https://doi.org/10.1103/PhysRevB.103.195130}{Exploration of Hg-based cuprate superconductors by Raman spectroscopy under hydrostatic pressure}, Phys. Rev. B \textbf{103}, 195130 (2021).
\bibitem{fese10} I. Panas, \href{https://doi.org/10.1103/PhysRevB.82.064508}{Quantum chemical formulation of high-$T_c$ superconductivity applied to $\alpha$-FeSe}, Phys. Rev. B \textbf{82}, 064508 (2010).
\bibitem{fisher} M. E. Fisher, M. N. Barber, and D. Jasnow, \href{https://doi.org/10.1103/PhysRevA.8.1111}{Helicity modulus, superfluidity, and scaling in isotropic systems}, Phys. Rev. A \textbf{8}, 1111 (1973).
\bibitem{anderson87} P. W. Anderson, \href{https://doi.org/10.1126/science.235.4793.1196}{The resonating valence bond state in La$_2$CuO$_4$ and superconductivity}, Science \textbf{235}, 1196--1198 (1987).
\bibitem{tsuei94} C. C. Tsuei \textit{et al.}, \href{https://doi.org/10.1103/PhysRevLett.73.593}{Pairing symmetry and flux quantization in a tricrystal superconducting ring of YBa$_2$Cu$_3$O$_{7-\delta}$}, Phys. Rev. Lett. \textbf{73}, 593 (1994).
\bibitem{scalapino93} D. J. Scalapino, S. R. White, and S. Zhang, \href{https://doi.org/10.1103/PhysRevB.47.7995}{Insulator, metal, or superconductor: The criteria}, Phys. Rev. B \textbf{47}, 7995 (1993).
\bibitem{laplace16} Y. Laplace and A. Cavalleri, \href{https://doi.org/10.1080/23746149.2016.1212671}{Josephson plasmonics in layered superconductors}, Adv. Phys. X \textbf{1}, 387--411 (2016).
\end{thebibliography}
\end{document}